\documentclass{article}

\usepackage[12pt]{extsizes}
\usepackage[utf8]{inputenc}
\usepackage{amsmath}
\usepackage{amssymb}
\usepackage{amsthm}
\usepackage{amsfonts}
\usepackage[numbers,sort&compress]{natbib}
\usepackage{graphicx}
\usepackage{lipsum}
\usepackage{enumitem}
\usepackage[font=footnotesize,labelfont=bf]{caption}
\usepackage{mdframed}
\usepackage{authblk}
\usepackage{longtable}
\usepackage{subfigure}
\usepackage[subfigure]{tocloft}
\usepackage[dvipsnames,table]{xcolor}
\usepackage[hidelinks]{hyperref}
\usepackage{mathtools}
\usepackage{relsize}
\usepackage{multirow}
\usepackage{booktabs}
\usepackage{tabularx}
\usepackage{bbding}
\usepackage{listings}
\usepackage{xspace}
\usepackage[ruled,vlined]{algorithm2e}
\usepackage{multirow}
\usepackage[p,osf]{cochineal}
\usepackage[scale=.95,type1]{cabin}
\usepackage[cochineal,bigdelims,cmintegrals,vvarbb]{newtxmath}
\usepackage[zerostyle=c,scaled=.94]{newtxtt}
\usepackage[cal=boondoxo]{mathalfa}
\usepackage{microtype}
\usepackage{multirow}
\usepackage{adjustbox}
\usepackage{etoolbox}
\usepackage{lmodern}
\usepackage{csquotes}

\usepackage{caption}
\usepackage{geometry}
\usepackage{tcolorbox}
\tcbuselibrary{breakable,skins}
\usepackage{xcolor}

\definecolor{myurlcolor}{HTML}{123463}
\definecolor{dc_color}{RGB}{230, 245, 244}
\definecolor{ds_color}{RGB}{195, 230, 227}
\definecolor{ms_color}{RGB}{150, 214, 209}
\hypersetup{
    colorlinks=true,
    linkcolor=red,
    filecolor=black,      
    urlcolor=black,
    citecolor=blue
}

\apptocmd{\thebibliography}{\raggedright}{}{}

\makeatletter
\patchcmd{\@maketitle}{\LARGE \@title}{\fontsize{30}{19.2}\selectfont\@title}{}{}
\makeatother
\usepackage{cleveref}
\usepackage{float}
\Crefname{section}{Sec.}{Secs.}
\Crefname{equation}{Eq.}{Eqs.}
\Crefname{figure}{Fig.}{Figs.}
\Crefname{tabular}{Tab.}{Tabs.}

\usepackage{amsmath,amsfonts,bm}

\def\eqref#1{equation~\ref{#1}}

\DeclareMathAlphabet{\mathsfit}{\encodingdefault}{\sfdefault}{m}{sl}
\SetMathAlphabet{\mathsfit}{bold}{\encodingdefault}{\sfdefault}{bx}{n}

\newcommand{\hide}[1]{}
\usepackage{tabularx}
\usepackage{ragged2e}
\usepackage{setspace}
\usepackage{etoc}
\newcolumntype{L}[1]{>{\RaggedRight\arraybackslash}p{#1}}

\newcommand{\method}{VIMA\xspace}

\title{\LARGE\textbf{Agentic Virtual Cells for Genome-Scale\\ Metabolic Simulation}}

\author[1]{Yiming Wu}
\author[1]{Zheng Chen\thanks{Corresponding author: \href{mailto:chenz@sanken.osaka-u.ac.jp}{chenz@sanken.osaka-u.ac.jp}}}
\author[2]{Ziwei Yang}
\author[1]{Xihao Piao}
\author[3]{Zifeng Wang}
\author[1]{Yasuko Matsubara}
\author[1]{Yasushi Sakurai}

\affil[1]{SANKEN, The University of Osaka, Osaka, Japan}
\affil[2]{Bioinformatics Center, Institute for Chemical Research, Kyoto University, Kyoto, Japan}
\affil[3]{National Institutes of Health (NIH), Bethesda, USA}

\date{}
\begin{document}

\maketitle
\captionsetup[table]{name=Table}

\spacing{1.38}
\begin{abstract}

While virtual cells have advanced prediction of responses, biological experimentation requires specification of experimental conditions and mechanistic simulation. Genome-scale metabolic models (GEMs) provide a basis for such experiments, but mathematically feasible simulations can yield biologically misleading results.

In this work, we introduce \method, an agentic virtual cell that integrates AI with GEMs to translate questions into inspectable experiments. \method interprets intent, selects models, specifies conditions and perturbations, and investigates phenotypes and flux distributions. Central to \method is an explicit experiment specification that separates assumptions from execution, enabling users to inspect settings. To evaluate \method, we constructed a benchmark of 419 cases spanning five metabolic tasks, five GEMs and two organisms. \method outperformed four baselines on four of five tasks, achieving accuracies of 80.2--95.9\%. \method recovered experimentally measured metabolic flux patterns across growth conditions. These results demonstrate potential of agentic virtual cells to extend modeling beyond prediction towards \textit{in silico} experimentation.

\end{abstract}

\spacing{1.38}
\newpage
\etocdepthtag.toc{main}
\section*{Introduction}

A long-standing goal of computational biology is the virtual cell: a model of a living cell on which researchers can run experiments that would be slow, costly or impossible at the bench \cite{karr2012wholecell}.
Recent artificial intelligence (AI) models trained on large single-cell datasets have advanced this goal by learning representations that predict cell states and responses to genetic perturbations \cite{bunne2024virtualcell,cui2024scgpt,roohani2024gears}.
To test a hypothesis, however, a researcher must also be able to set the conditions of an experiment explicitly, introduce a defined perturbation and trace its effect through the underlying biochemistry.
Mechanistic models provide these controls {\cite{resasco2012virtual}}, but building them for a whole cell remains a major undertaking \cite{karr2012wholecell}.
Metabolism is a tractable place to start, because its reactions are well catalogued and connect genetic and environmental changes directly to growth {\cite{thiele2010protocol}}.

Genome-scale metabolic models (GEMs) are curated, though incomplete, reconstructions of an organism's metabolic reactions, their stoichiometry and the gene--protein--reaction rules that link them to genes.\cite{king2016bigg, lieven2020memote}.
Flux balance analysis (FBA) uses a GEM to compute reaction rates (fluxes) at steady state that optimize an objective such as growth under specified constraints; the optimum need not be unique \cite{ng2022constraint,orth2010fba,muller2013fast,kenefake2022improved}.
These constraint-based methods are widely used in disease modeling {\cite{li2023genome}}, metabolic engineering and perturbation analysis \cite{zhang2016applications,simeonidis2015genome,ravi2021deltafba}.
Yet to turn a biological question into a simulation, the user must choose a model, define the medium, set uptake bounds, select an objective and an algorithm, and write the code; each decision demands expertise in both biology and modeling software {\cite{bernstein2021addressing}}.
Moreover, mistakes are rarely flagged.
If glucose uptake is left open when simulating growth on acetate, for example, the optimization still returns a feasible flux distribution, but for a different experiment than the one intended.

Recent advances in agentic AI offer new opportunities to make mechanistic metabolic modeling more accessible. General-purpose biomedical systems such as Biomni integrate large language models (LLMs) with computational tools \cite{huang2026autonomous}, while specialized systems such as ChatGEM and MechAInistic apply LLMs to metabolic modeling \cite{chowdhury2026chatgem,loecker2026mechainistic}. Related efforts have also explored AI-assisted mechanistic modeling of yeast \cite{qian2026virtualyeast}. However, automating metabolic simulations does not necessarily ensure that they preserve the underlying biological intent. A mathematically feasible solution may result from incorrectly specified experimental conditions \cite{machado2018fast,mendoza2019systematic}. Addressing this challenge requires two complementary design principles: explicit representation of biological assumptions for inspection and correction, and controlled computational execution through verified procedures. Evaluation must also extend beyond computational correctness to assess whether the system recovers reference biological outcomes and reproduces experimentally measured metabolic fluxes.

Here we introduce the concept of an agentic virtual cell and instantiate it as \method, an agentic virtual metabolism system that turns a natural-language question into an executable and inspectable GEM experiment.
We use ``virtual cell'' in a constraint-based sense: \method simulates steady-state metabolism and does not model regulation or kinetics.
\method proceeds in four stages.
It first works with the user to produce a research-target checklist that records the organism, model, medium, exchange bounds, objective, perturbation and algorithm.
A reasoning agent then grounds these entries in retrieved literature and model documentation, mapping informal descriptions to model identifiers and constraints.
An experiment-execution agent runs the checklist by filling predefined COBRApy code templates in an isolated sandbox rather than writing arbitrary code {\cite{hu2026coala}}, and a final stage interprets the results in a report with figures.
Because specification is separated from execution, the key assumptions are recorded explicitly and can be corrected before results are trusted.
\method is intended both for biologists who want to test metabolic hypotheses without learning modeling software and for modelers who want to run and audit many simulations consistently.

To evaluate \method, we assembled a benchmark of 419 cases spanning five GEMs, two organisms (\textit{Escherichia coli} and \textit{Saccharomyces cerevisiae}) and five tasks: FBA growth-rate prediction, gene knockout (is a gene essential?), phenotype prediction (does the cell grow?), pathway analysis (is a pathway active?) and constraint-based analysis (does growth increase or decrease after an environmental change?).
Each case is scored against a reference answer; for 318 cases this is an experimental phenotype or a published value, and for 101 cases it is a reference computed with COBRApy {\cite{ebrahim2013cobrapy, becker2007quantitative}}.
\method outperformed four baselines overall, with accuracies from 80.2\% for gene knockout to 95.9\% for pathway analysis; gene knockout accuracy rose from 18.9\% for the standalone LLM to 80.2\%.
We then used \method to reproduce published experimental flux analyses, including $^{13}$C metabolic flux analysis ($^{13}$C-MFA), which infers intracellular fluxes from isotope labelling.
\method selected the iML1515 model and configured each condition, including blocking glucose uptake for non-glucose substrates; predicted fluxes from parsimonious FBA correlated with measured fluxes (Spearman's $\rho = 0.893$ for glucose in one dataset, 0.670--0.940 across four carbon sources in another), with known steady-state discrepancies in the tricarboxylic acid cycle and glyoxylate shunt.
When glucose uptake was deliberately left open in the acetate condition, the simulation still ran, but agreement with acetate data fell from $\rho = 0.670$ to $-0.063$, and the fluxes matched glucose data better ($\rho = 0.866$).
These results indicate that \method can make constraint-based in silico experiments accessible while keeping their assumptions open to scrutiny.

\section*{Results}
\subsection*{\method for virtual metabolic experiments}

\begin{figure}[t]
  \centering
  \includegraphics[width=\linewidth]{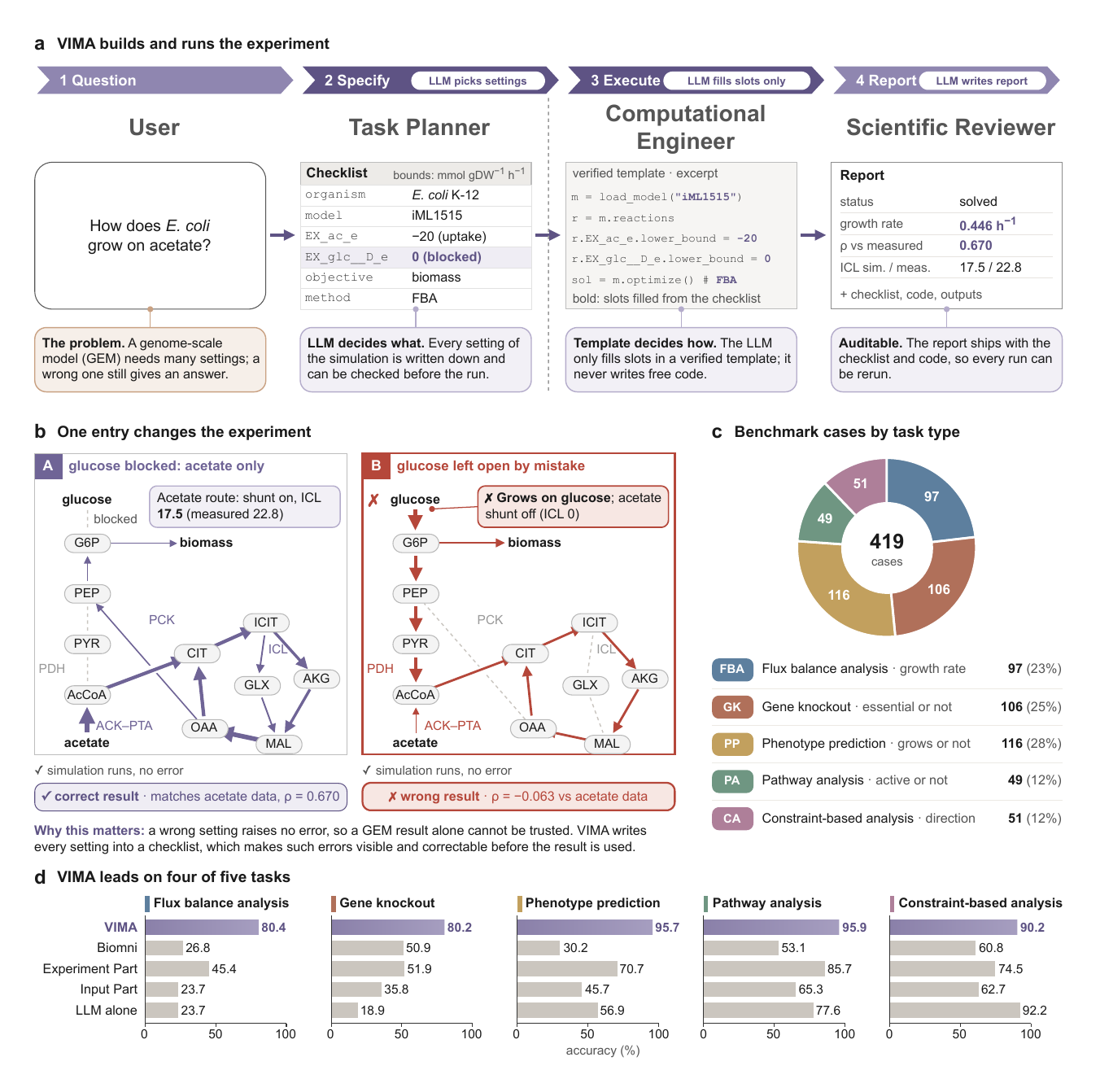}
  \caption{\textbf{\method makes in silico metabolic experiments explicit and checkable.}
\textbf{a,} Workflow in four steps. The user asks a question in natural language (1). The Task Planner writes every setting of the simulation into a checklist, asking the user for missing entries and grounding them in literature and model documentation (2). The Computational Engineer fills the checklist values into a verified COBRApy template and runs it in a sandbox (3). The Scientific Reviewer interprets the output and returns a report together with the checklist, code and outputs (4). Labels on the step bar state what the language model (LLM) does in each step; the dashed line separates what is simulated (checklist) from how it is run (template). Bounds are in mmol\,gDW$^{-1}$\,h$^{-1}$; negative values denote uptake.
\textbf{b,} One checklist entry changes the experiment. For growth of \textit{E. coli} on acetate, blocking glucose uptake (A) yields an active glyoxylate shunt (isocitrate lyase, ICL, flux 17.5\% of carbon uptake; measured 22.8\%), whereas leaving it open (B) yields glucose-driven growth with no shunt flux. Both simulations are solved without error, but only A agrees with the acetate measurements; red marks where B goes wrong (Spearman $\rho=0.670$ versus $-0.063$; B agrees with glucose data, $\rho=0.866$). In A, line widths are the \method fluxes on acetate normalised to carbon uptake (Fig.~\ref{fig:composite}a), with acetate entering through ACK--PTA; B is schematic. Dashed lines indicate zero flux.
\textbf{c,} Number of benchmark cases per task type (419 in total) and the read-out of each task.
\textbf{d,} Accuracy of \method and four baselines (Biomni, Experiment Part, Input Part and the LLM alone) on each task type over all benchmark models (419 cases).}
  \label{fig:kg_stats}
\end{figure}

\begin{figure}[p]
  \centering
  \includegraphics[width=\linewidth]{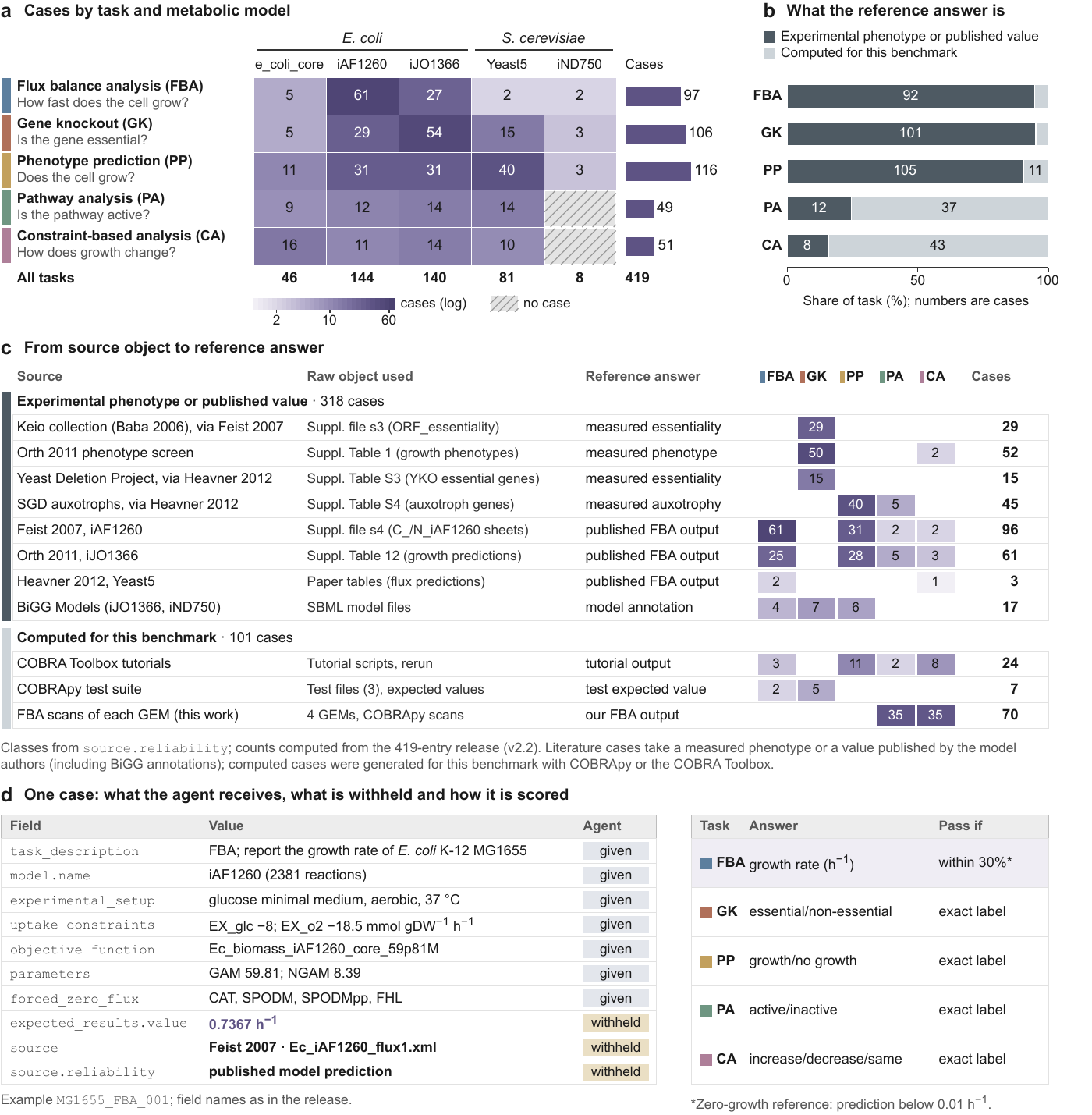}
  \caption{\textbf{Composition and provenance of the 419-case benchmark.}
\textbf{a,} Cases by task type and genome-scale metabolic model; colour encodes the number of cases (log scale), hatched cells have no cases, and bars give the total per task.
\textbf{b,} Nature of the reference answer for each task: an experimental phenotype or a published value (318 cases), or a reference computed for this benchmark (101 cases).
\textbf{c,} Source objects from which the reference answers were extracted, grouped by the two classes in \textbf{b}, with the number of cases per task.
\textbf{d,} Example case \texttt{MG1655\_FBA\_001}: fields given to the agent and fields withheld for scoring (left), and the pass criterion for each task (right). FBA predictions pass within 30\% of the reference growth rate; for zero-growth references the prediction must be below 0.01\,h$^{-1}$. All counts are computed from the released dataset.}
  \label{fig:Data}
\end{figure}

\begin{figure}[p]
  \centering
  \includegraphics[width=\linewidth]{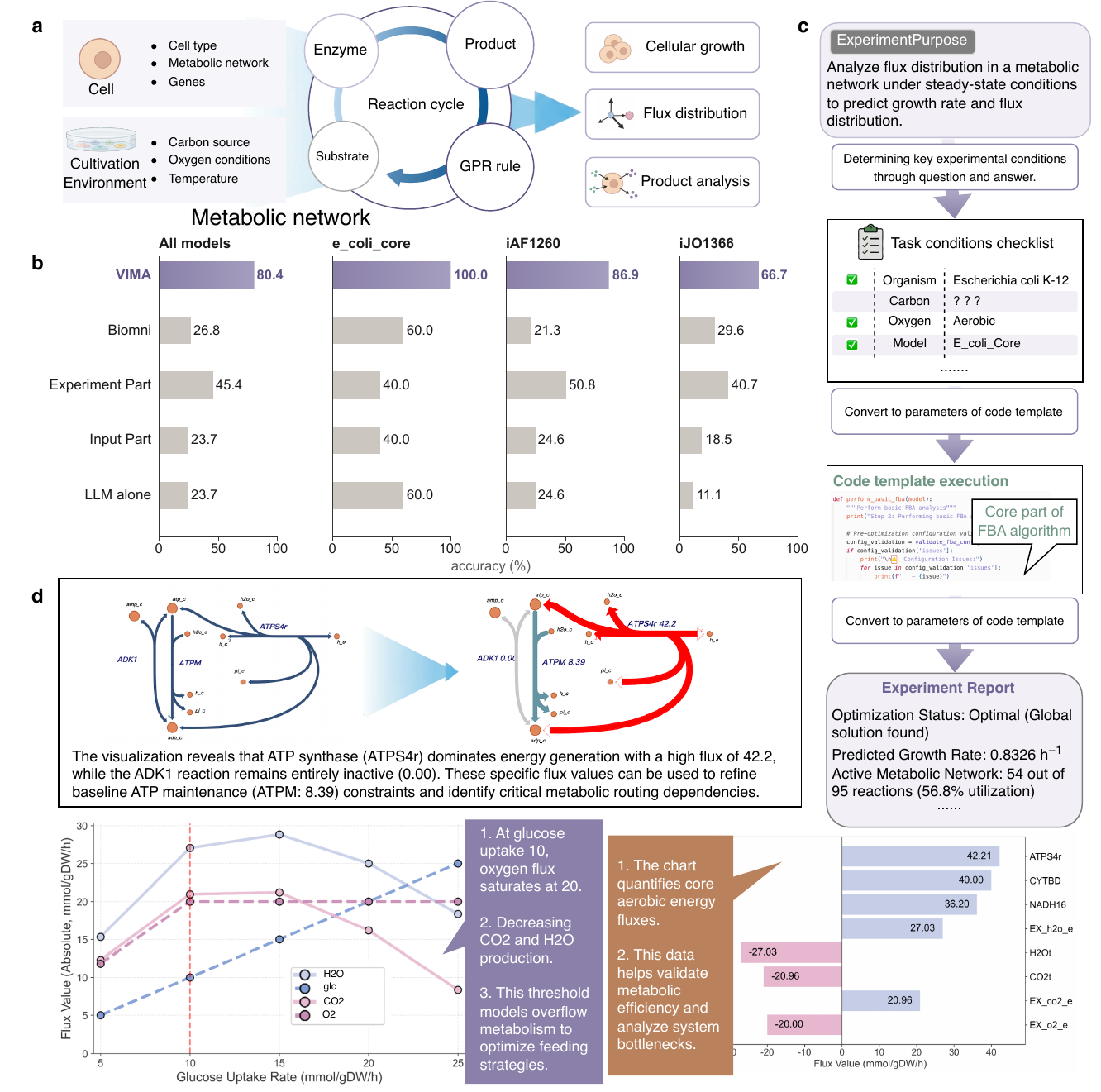}
      \caption{\textbf{Flux balance analysis and benchmark performance.}
\textbf{a,} Workflow from metabolic network reconstruction to constraint-based computation, predicting a global flux distribution under steady-state assumptions.
\textbf{b,} Accuracy of \method and four baselines (Biomni, Experiment Part, Input Part and the LLM alone) on the FBA benchmark, over all models and for \textit{e\_coli\_core}, iAF1260 and iJO1366; the other models are included in the overall value but not shown separately.
\textbf{c,} Example run: the experiment purpose, the checklist completed through questions and answers (the carbon source is initially missing), the template execution and the report (growth rate 0.833\,h$^{-1}$; 54 of 95 reactions active).
\textbf{d,} Predicted flux state. Top, energy module without (left) and with (right) the fluxes of this run: ATP synthase (ATPS4r, 42.2) dominates, adenylate kinase (ADK1) is inactive and ATP maintenance (ATPM) carries 8.39\,mmol\,gDW$^{-1}$\,h$^{-1}$. Bottom left, water, glucose, CO$_2$ and O$_2$ fluxes across glucose uptake rates; oxygen uptake saturates at 20 from a glucose uptake of 10. Bottom right, the eight reactions with the largest absolute flux.}
  \label{fig:FBA}
\end{figure}

\begin{figure}[p]
  \centering
  \includegraphics[width=\linewidth]{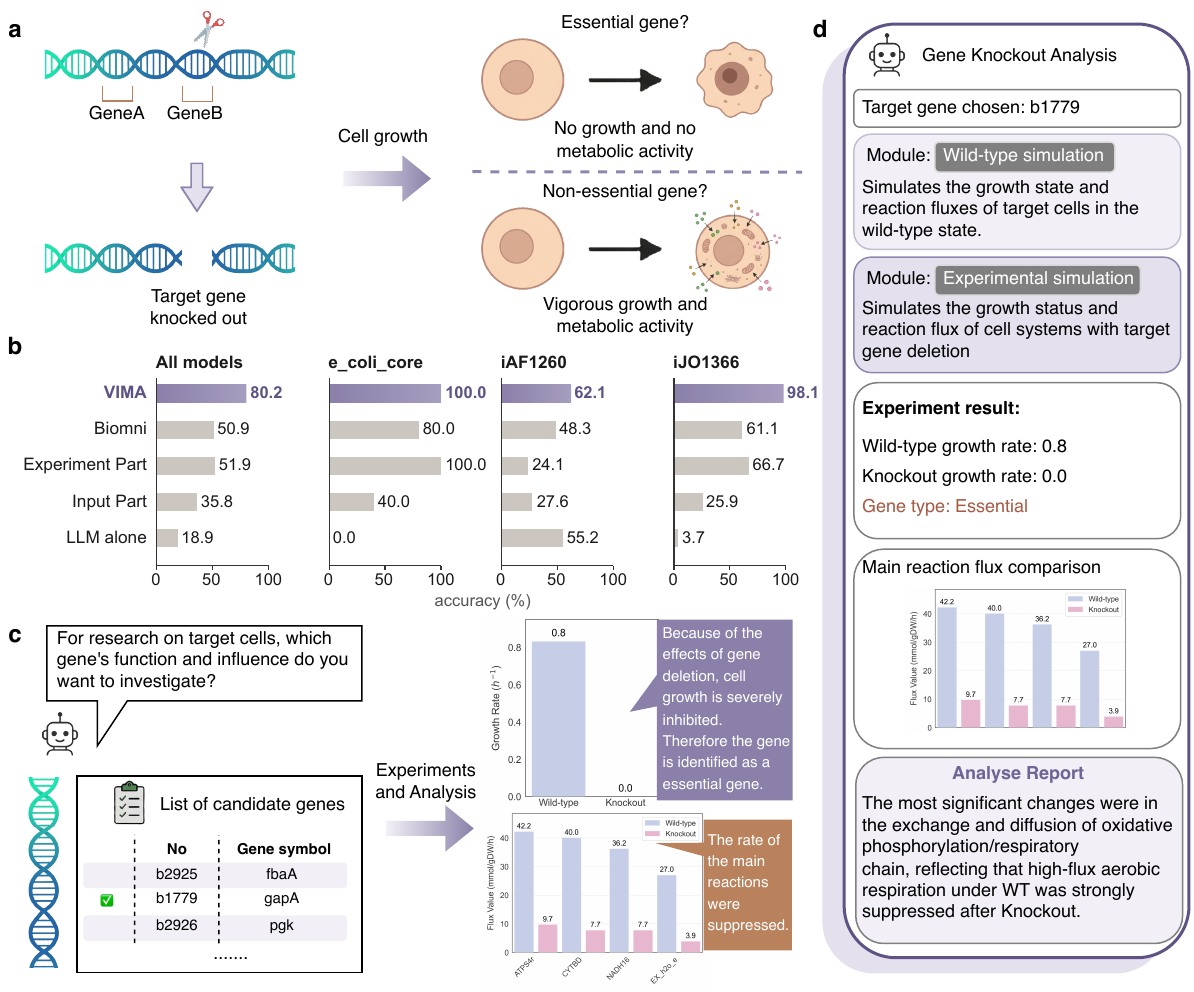}
        \caption{\textbf{Gene knockout analysis and benchmarking.}
\textbf{a,} Conceptual basis of targeted gene perturbation. Gene deletion is represented through the corresponding gene-protein-reaction association, and its metabolic consequence is assessed from the resulting change in biomass production and reaction fluxes.
\textbf{b,} Accuracy of \method and four baselines (Biomni, Experiment Part, Input Part and the LLM alone) on the gene-knockout benchmark, over all models and for \textit{e\_coli\_core}, iAF1260 and iJO1366; the other models are included in the overall value but not shown separately.
\textbf{c,} Task instantiation and gene selection: the natural-language research intent is parsed and mapped to a target gene (\textit{gapA}, b1779) from a candidate list for downstream mechanistic analysis.
\textbf{d,} Knockout report: wild-type and knockout simulations, the resulting growth rates (0.8 and 0.0\,h$^{-1}$; essential gene) and the reactions most affected by the deletion, chiefly in oxidative phosphorylation.
}
  \label{fig:GK}
\end{figure}

\begin{figure}[p]
  \centering
  \includegraphics[width=0.9\linewidth]{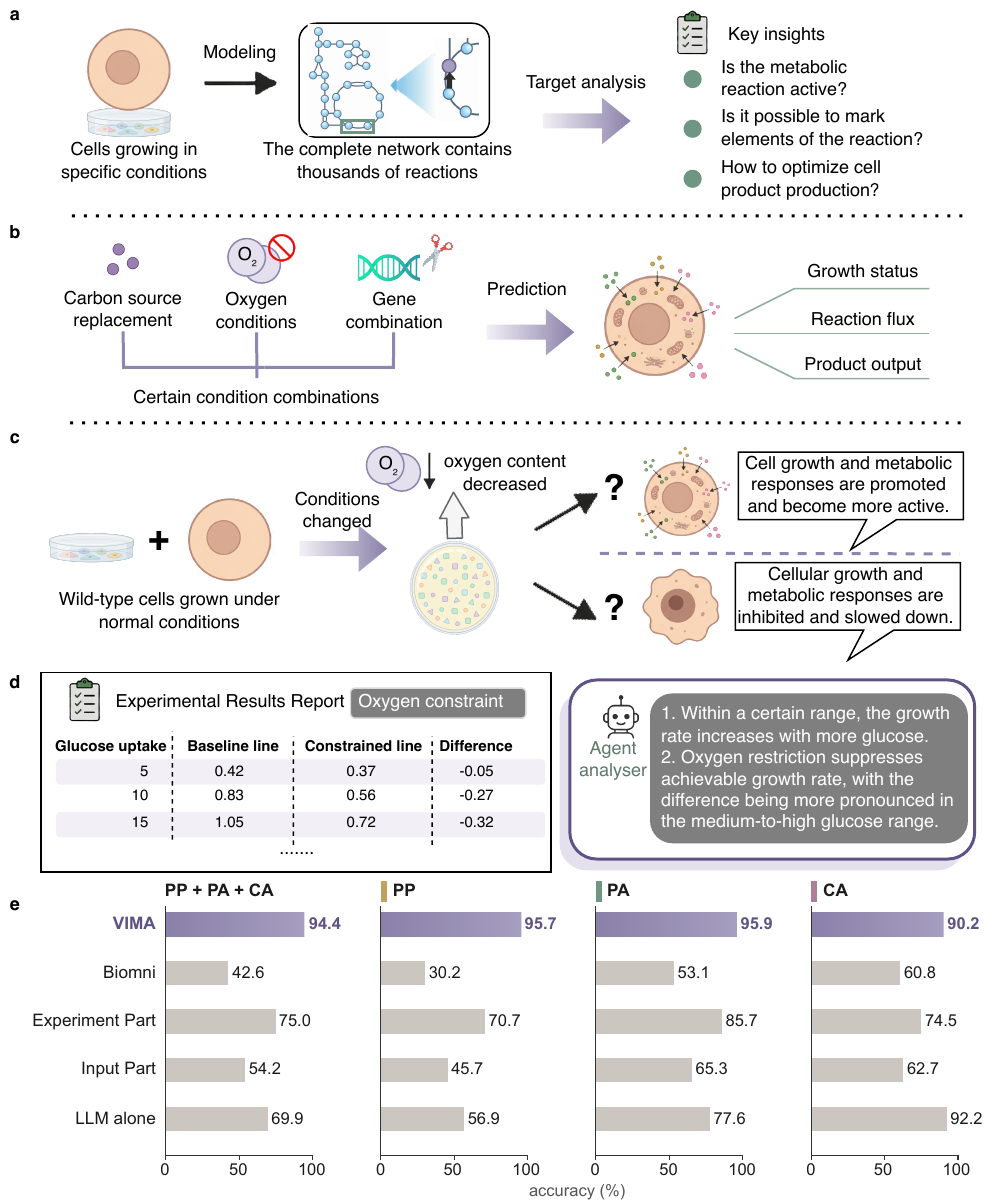}
    \caption{\textbf{Virtual metabolic analysis under genetic and environmental perturbations.}
    \textbf{a,} An overview of pathway analysis based on genome-scale metabolic models (GEMs), linking cellular systems with reconstructed metabolic networks.
    \textbf{b,} Genetic and environmental perturbations used to configure phenotype-prediction experiments to examine their effects on cellular metabolic states and responses.
    \textbf{c,} Conceptual illustration of constraint-based analysis, observing cellular responses under different oxygen conditions.
    \textbf{d,} Representative \method report on oxygen-constrained growth. The table compares predicted growth rates under baseline and oxygen-constrained conditions across different glucose uptake rates. The agent-generated interpretation summarizes the increasing growth penalty associated with oxygen restriction as glucose availability increases.
    \textbf{e,} Accuracy of \method and four baselines (Biomni, Experiment Part, Input Part and the LLM alone) on phenotype prediction (PP), pathway analysis (PA) and constraint-based analysis (CA), pooled and separately.}
  \label{fig:test1}
\end{figure}

\begin{figure}[p]
  \centering
  \includegraphics[width=0.9\linewidth]{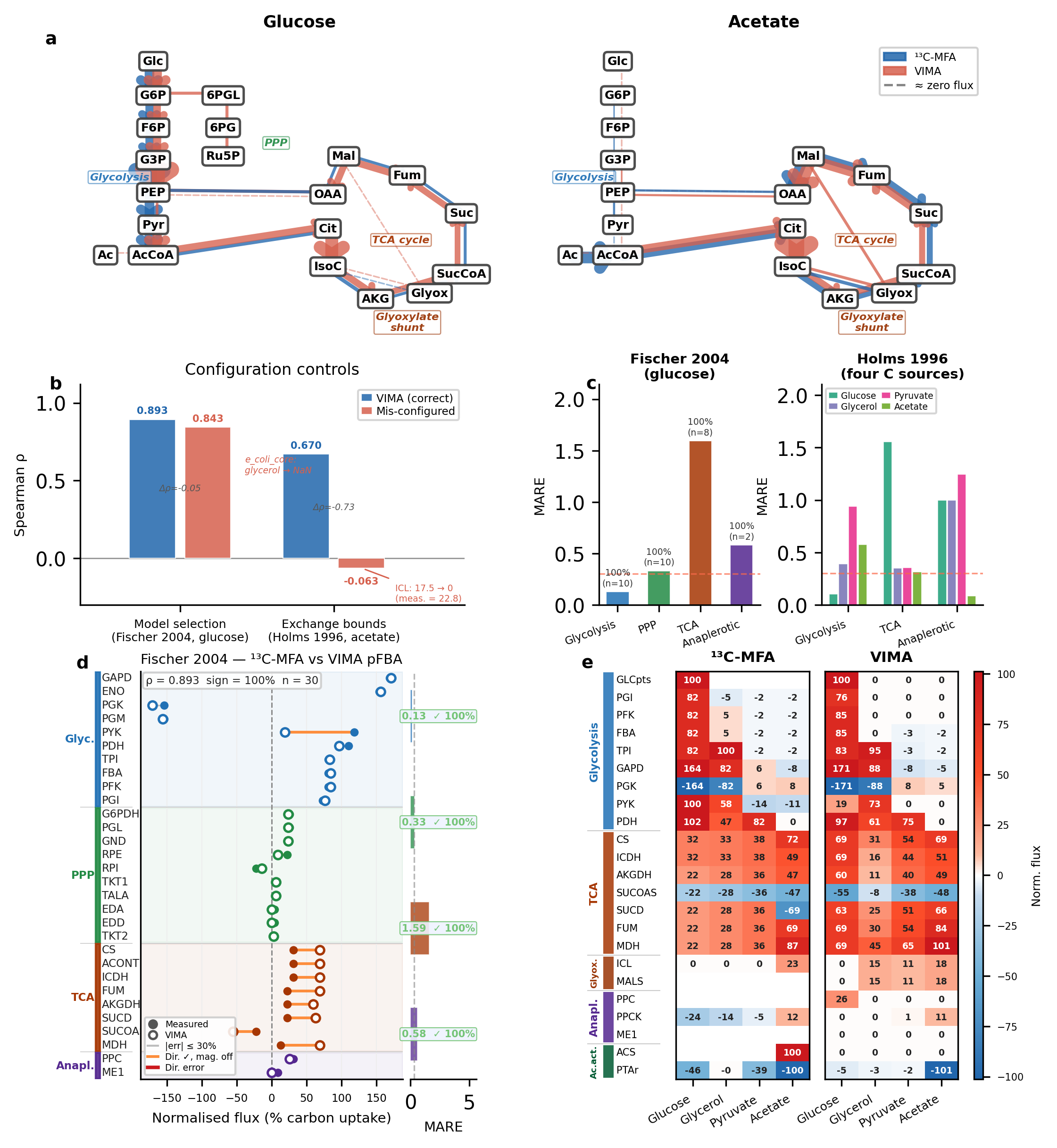}
  \caption{\textbf{Biological fidelity of \method across five growth conditions.}
\textbf{a,} Maps of central carbon metabolism (CCM) for glucose (left) and acetate (right), comparing measured fluxes from Holms~1996 (blue) with \method pFBA predictions (red). Arrow width is proportional to normalised flux; dashed arrows indicate near-zero flux.
\textbf{b,} Effects of configuration errors on Spearman correlation. Model selection on Fischer~2004 glucose: iML1515 ($\rho=0.893$) versus \textit{e\_coli\_core} ($\rho=0.843$), which cannot simulate the glycerol condition (no glycerol exchange reaction). Exchange-bound specification on Holms~1996 acetate: correct configuration ($\rho=0.670$) versus unblocked glucose uptake ($\rho=-0.063$, $p=0.78$), which suppresses ICL flux from $17.5$ to $0$ (measured $22.8$; \% of carbon uptake). Blue, correct configuration; red, misconfigured run.
\textbf{c,} Per-pathway mean absolute relative error (MARE; lower is better) for Fischer~2004 glucose (left) and the four Holms~1996 carbon sources (right). Dashed lines indicate the $30\%$ error threshold.
\textbf{d,} Reaction-level flux comparison for 30 CCM reactions in Fischer~2004. Filled dots indicate $^{13}$C-MFA measurements and open dots indicate \method predictions. Connecting lines are grey for relative error $\leq 30\%$, orange for the correct direction with a larger error and red for the wrong direction. Fluxes are in \% of carbon uptake. Overall Spearman correlation is $\rho=0.893$, and all fluxes have the measured direction.
\textbf{e,} Heatmaps comparing predicted and measured fluxes across 22 CCM reactions under four Holms~1996 conditions. Spearman correlations are $0.907$ for glucose, $0.940$ for glycerol, $0.796$ for pyruvate, and $0.670$ for acetate.}
  \label{fig:composite}
\end{figure}

\method translates natural-language metabolic questions into simulation reports accompanied by experimental specifications and executable code. 
The workflow comprises four stages coordinated by three LLM-driven modules (Fig.~\ref{fig:kg_stats}a). 
The Task Planner first interprets biological intent, identifies missing information through user interaction, and constructs a research-target checklist specifying the metabolic model, medium, exchange bounds, objective function, and perturbations. 
These specifications are grounded in retrieved literature and model documentation to map biological descriptions to model-specific identifiers and constraints. 
The Computational Engineer then converts the checklist into executable simulations using predefined COBRApy templates in an isolated sandbox. 
The Scientific Reviewer interprets the simulation outputs and generates a report with visualizations. 
The checklist thus defines what is simulated, while the code template determines how it is executed. 
Both are archived alongside simulation outputs to support reproducibility.
By separating experimental specification from computational execution, \method makes assumptions explicit and correctable, even when incorrect settings yield feasible solutions (Fig.~\ref{fig:kg_stats}b).
To assess the capabilities of \method, we constructed a benchmark of 419 cases spanning five metabolic tasks: flux balance analysis (FBA), gene knockout (GK), phenotype prediction (PP), pathway analysis (PA), and constraint-based analysis (CA) (Fig.~\ref{fig:kg_stats}c).
We compared \method against Biomni, the standalone LLM, and two component-level ablations.
\method achieved the highest overall accuracy (87.6\% versus 62.3\% for the best baseline) and outperformed all baselines on four of the five tasks, with accuracies of 80.4\%, 80.2\%, 95.7\%, 95.9\%, and 90.2\%, respectively (Fig.~\ref{fig:kg_stats}d).

The benchmark was designed to evaluate metabolic modeling capabilities across diverse biological conditions, task types, and model structures.
It comprises 419 cases covering five GEMs and two organisms, \textit{Escherichia coli} and \textit{Saccharomyces cerevisiae}, with varying coverage across task--model combinations and 49--116 cases per task (Fig.~\ref{fig:Data}a).
Of these, 318 cases (75.9\%) have reference outcomes extracted from published studies or curated databases, while 101 cases (24.1\%) have computationally generated references (Fig.~\ref{fig:Data}b).
The former include 141 experimentally measured phenotypes from gene essentiality and growth phenotype screens, and 177 reference outcomes extracted from published metabolic simulations or model annotations.
The latter were generated using COBRApy or the COBRA Toolbox to extend benchmark coverage across metabolic tasks and models (Fig.~\ref{fig:Data}c).
Each case provides a natural-language request and the corresponding experimental conditions, while withholding the reference outcome and its source information for evaluation.
FBA predictions are evaluated against reference growth rates using a 30\% tolerance, with predictions below 0.01~h$^{-1}$ accepted for zero-growth cases, whereas the remaining tasks require an exact categorical match (Fig.~\ref{fig:Data}d).

\subsection*{Quantitative flux states can be reconstructed from biological descriptions}
We first asked \method to predict the steady-state flux distribution and growth rate of \textit{E. coli} K-12 under aerobic, carbon-limited conditions with the \verb|e_coli_core| model (Fig.~\ref{fig:FBA}a); across the FBA benchmark, \method was correct in 80.4\% of cases (Fig.~\ref{fig:FBA}b).
\method asked the user for the missing carbon source, set a glucose-limited aerobic medium and specified biomass formation as the objective (Fig.~\ref{fig:FBA}c).
The resulting FBA predicted a growth rate of 0.833\,h$^{-1}$, with 54 of 95 reactions carrying flux (56.8\% of the network).
Oxidative phosphorylation dominated the flux distribution: ATP synthase (\verb|ATPS4r|) carried the largest flux, 42.2\,mmol\,gDW$^{-1}$\,h$^{-1}$ (millimoles per gram dry cell weight per hour; Fig.~\ref{fig:FBA}d).
A scan of glucose uptake from 5 to 25\,mmol\,gDW$^{-1}$\,h$^{-1}$ raised growth from 0.42 to 1.37\,h$^{-1}$, with smaller gains once oxygen uptake reached its bound of 20.
At the reference condition the model also secreted a small amount of acetate (1.8\,mmol\,gDW$^{-1}$\,h$^{-1}$) alongside CO$_2$ and H$_2$O, consistent with overflow metabolism, in which \textit{E. coli} secretes acetate even when oxygen is available.

\subsection*{Genetic perturbations can be translated into mechanistic metabolic phenotypes}
We next asked \method to predict the consequence of deleting \textit{gapA} (b1779) in \verb|e_coli_core| (Fig.~\ref{fig:GK}a).
Across the gene-knockout benchmark, \method reached an accuracy of 80.2\% (100.0\% on \verb|e_coli_core|, 98.1\% on iJO1366 and 62.1\% on iAF1260), compared with 18.9\% for the LLM alone (Fig.~\ref{fig:GK}b).
In this case, \method mapped the request to the target gene (Fig.~\ref{fig:GK}c), computed the wild-type growth rate (0.833\,h$^{-1}$) and then re-solved the network with the deletion imposed through the gene--protein--reaction rules.
Growth fell to 0\,h$^{-1}$, so \method classified \textit{gapA} as essential, in agreement with the reference phenotype.
The knockout also cut the respiratory fluxes by 77--86\%, for example ATP synthase (\verb|ATPS4r|) from 42.2 to 9.7 (Fig.~\ref{fig:GK}d); the remaining flux supplies the fixed ATP demand for cell maintenance.
Accuracy was lower on the \textit{S. cerevisiae} models Yeast5 (46.7\%, 7 of 15 cases) and iND750 (2 of 3 cases), possibly reflecting the greater structural complexity and sparser experimental annotation of the eukaryotic network.

\subsection*{Environmental and pathway perturbations can be translated into metabolic phenotypes and flux responses}
On the three remaining tasks (Fig.~\ref{fig:test1}a--c), \method reached accuracies of 95.7\% for PP, 95.9\% for PA and 90.2\% for CA (per model, Supplementary Fig.~\ref{fig:Ba}).
The three examples below start from the same wild-type state, \verb|e_coli_core| under aerobic, glucose-limited conditions; all fluxes are in mmol\,gDW$^{-1}$\,h$^{-1}$.

For PP, \method set the exchange bounds and the biomass objective; the predicted growth rate exceeded the threshold of 0.01\,h$^{-1}$, giving a positive growth phenotype that matched the reference label.
The flux state, the same as in the FBA example, was that of aerobic respiration: secretion of water (27.0), CO$_2$ (21.0), protons (18.5) and a little acetate (1.8), an oxygen uptake of 20.0 and high flux through ATP synthase (42.2) and NADH dehydrogenase (\verb|NADH16|, 36.2) (Supplementary Fig.~\ref{fig:Re}a).

For PA, \method identified the glycolytic reaction set and classified glycolysis as active using a flux-magnitude threshold.
Setting the bounds of all glycolytic reactions to zero reduced biomass flux to nearly zero and cut the energy and exchange fluxes by 83--100\%, for example \verb|ATPS4r| from 42.2 to 7.0 and CO$_2$ exchange from 21.0 to 3.1 (Supplementary Fig.~\ref{fig:Re}b).
The 30 largest flux changes spanned glycolysis, the TCA cycle and oxidative phosphorylation, suggesting that alternative pathways could not sustain biomass production.

For CA, a tighter oxygen bound reduced the respiratory fluxes by 41--43\% (\verb|ATPS4r| from 42.2 to 24.9), consistent with reduced respiration (Supplementary Fig.~\ref{fig:Re}c).
A scan across glucose uptake rates showed that the growth penalty of oxygen limitation increased with glucose availability, from 0.05\,h$^{-1}$ at an uptake of 5 to 0.32\,h$^{-1}$ at 15 (baseline 1.05 versus constrained 0.72\,h$^{-1}$), which the generated report identified (Fig.~\ref{fig:test1}d).
Together with the benchmark accuracies (Fig.~\ref{fig:test1}e), these cases show that \method can predict growth phenotypes and resolve the associated flux changes under pathway and environmental perturbations.

\subsection*{\method recovers metabolic flux patterns across diverse growth conditions}

We compared flux predictions of \method, obtained by pFBA, with two flux datasets, a $^{13}$C metabolic flux analysis ($^{13}$C-MFA)~\cite{antoniewicz2015methods} dataset (Fischer~2004~\cite{fischer2004metabolic}) and a flux analysis dataset (Holms~1996~\cite{holms1996flux}), spanning five growth conditions and 52 mapped reactions (30 and 22) of central carbon metabolism (CCM).
In each condition, \method chose the metabolic model, exchange constraints and objective function from a natural-language description, without manual configuration; in all five runs it selected iML1515, a full genome-scale \textit{E. coli} model (2,712 reactions) that is not among the benchmark models but covers all tested conditions (Supplementary Table~\ref{tab:config}).

\paragraph{Agreement with measured fluxes.}
\method reproduced the main differences in flux routing between glucose and acetate growth (Fig.~\ref{fig:composite}a).
Per-pathway errors were highest in the TCA cycle under glucose (Fig.~\ref{fig:composite}c), consistent with the known overestimation of respiratory flux when the cell is assumed to maximize growth~\cite{yang2016kinetic}.
On the Fischer~2004 glucose dataset, measured fluxes correlated with Spearman's rank correlation $\rho = 0.893$ (1 means identical ranking), and all 30 comparable reactions had the measured flux direction (Fig.~\ref{fig:composite}d).
On the Holms~1996 dataset (\textit{E. coli} ML308 on glucose, glycerol, pyruvate and acetate), $\rho$ was 0.907, 0.940, 0.796 and 0.670 across 22 CCM reactions (Fig.~\ref{fig:composite}e); the lower agreement under pyruvate and acetate partly reflects the fact that the flux database we used, CeCaFDB~\cite{cecafdb}, stores reversible fluxes without their direction.

\paragraph{Glyoxylate shunt.}
The glyoxylate shunt, a bypass of part of the TCA cycle, is repressed on glucose and required for growth on acetate~\cite{kornberg1966role}.
\method predicted no isocitrate lyase (ICL) flux on glucose (measured 0) and an active shunt on acetate (17.5\% of carbon uptake; measured 22.8\%), but also predicted ICL flux on glycerol (14.6) and pyruvate (10.8), where none was measured.
This over-prediction is a known limitation of pFBA, which lacks the post-translational regulation of isocitrate dehydrogenase that represses the shunt outside acetate growth~\cite{yang2016kinetic}, rather than a configuration error.

\paragraph{Configuration controls.}
To test which decisions matter, we introduced deliberate misconfigurations (Fig.~\ref{fig:composite}b).
Leaving glucose uptake open (\texttt{EX\_glc\_\_D\_e} at its default $-10$\,mmol\,gDW$^{-1}$\,h$^{-1}$) in the acetate simulation lowered agreement with the acetate data from $\rho=0.670$ to $-0.063$ ($p=0.78$) and the share of fluxes with the measured direction from 91\% to 36\%, removed ICL flux (17.5 to 0) and produced fluxes that matched the glucose data instead ($\rho=0.866$)~\cite{covert2001regulation}.
Substituting the small textbook model \textit{e\_coli\_core} (95 reactions) for iML1515 lowered $\rho$ on Fischer~2004 glucose from 0.893 to 0.843, partly because the Entner--Doudoroff reactions (an alternative glycolytic route) are missing, and made the Holms~1996 glycerol condition impossible to simulate, because the model has no glycerol exchange reaction.
Both exchange-bound specification and model coverage therefore determine whether a simulation represents the intended experiment.

\section*{Discussion}

Virtual cells span complementary approaches: predictive models learn cellular responses from data, whereas mechanistic models such as GEMs encode biochemical constraints and permit systematic perturbation~\cite{lotfollahi2019scgen,roohani2024predicting}. Agentic systems add the translation of a biological question into a computational workflow, and their reliability depends on whether that translation yields a valid experiment. \method addresses this problem in virtual metabolism by connecting natural-language questions to GEM simulations through explicit specifications.

Across 419 benchmark cases, \method was the most accurate system overall and on four of the five task types, supporting explicit specification as a component of agentic metabolic modeling. Recovering the intended specification, executing a simulation and predicting a biological response are nevertheless distinct objectives. The configuration controls make this concrete: with glucose uptake left open, the acetate simulation ran successfully but matched glucose data ($\rho=0.866$) rather than acetate data ($\rho=-0.063$). Execution success alone therefore does not show that a virtual experiment answers the intended question.

Comparisons with measured fluxes provide independent evidence for a subset of conditions ($\rho=0.893$ for Fischer~2004 glucose and 0.670--0.940 across the Holms~1996 carbon sources). The remaining discrepancies, overestimated TCA flux on glucose and glyoxylate-shunt activity where none was measured, are consistent with the steady-state formulation and the absence of post-translational regulation of isocitrate dehydrogenase in pFBA. Explicit constraints support controlled perturbation analysis, but predictions remain bounded by the model and the optimization.

The contribution of \method is to make the construction of GEM-based experiments explicit and inspectable: the agent records the model, medium, exchange bounds, objective and perturbations, and the GEM computes the flux state, so the specification can be examined independently of the outcome. \method does not introduce a new reconstruction or remove the limitations of constraint-based modeling; it complements predictive virtual cells by addressing how computational experiments are specified and executed.

Performance also depended on the foundation model (Supplementary Fig.~\ref{fig:Co}). The GPT-based configuration performed best on all five tasks, but task success and accuracy did not always coincide: on FBA it completed 99.0\% of runs but answered 80.4\% correctly. The reliability of agentic virtual metabolism thus depends on the reasoning ability of the underlying model as well as on the workflow and the GEM.

Several limitations define the scope of these findings. First, only 141 benchmark references are measured phenotypes; the others are published model results or annotations (177) or were computed for this benchmark (101). Model-derived references inherit the assumptions of the tools that produced them and do not provide independent experimental validation. The experimental flux comparisons offer complementary evidence, but cover only a subset of conditions and reactions. Broader comparisons with independent measurements are needed. Second, GEM predictions are limited by network completeness and the assumptions of steady-state constraint-based modeling. Flux distributions may be non-unique, and pFBA results depend on the objective hierarchy and imposed constraints. Regulatory and dynamic processes are not fully represented~\cite{mori2016constrained}.
Third, the reliability of \method remains dependent on the underlying foundation model. 
Evaluation across multiple backbones does not establish robustness to all forms of ambiguity or unfamiliar biological contexts~\cite{sanchez2017improving}. 
Finally, the benchmark covers five task types, five GEMs, and two organisms, primarily in steady-state metabolic settings~\cite{adduri2026predicting}. The current results therefore do not establish generalization to other organisms, model classes, or broader cellular processes.

Future work should evaluate separately whether an agent reconstructs the intended experiment, whether its predictions agree with independent measurements and whether both generalize to unseen conditions~\cite{miller2026deep}. Model-coverage checks and constraint validation could catch configuration errors before simulation, and flux variability and sensitivity analyses could quantify uncertainty in predicted fluxes~\cite{mahadevan2003effects}. Extensions to enzyme-constrained and dynamic models, and combination with data-driven predictive models, would broaden the processes that can be studied; iterative comparison with new measurements will be needed to establish whether such systems support reliable hypothesis generation.

\clearpage
\makeatletter
\setlength{\@fptop}{0pt} 
\makeatother

\section*{Online Methods}\label{sec:methods}

\subsection*{The Multi-Agent Framework Architecture}
Our framework is designed as a modular, stateful system to bridge the gap between qualitative cellular metabolic (biological) questions and the computational method of genome-scale metabolic modeling. 
At its core, the system consists of three specialized functional components: the Task Planner for designing experimental processes, the Computational Engineer for experiment execution, and the Scientific Reviewer for integrating and summarizing the results.

Unlike conventional static computational pipelines, our work implements an autonomous agentic workflow that translates natural language research intents into precise metabolic simulations~\cite{sui2026medea}.
Through the combined efforts of modules of task interpretation, model selection, and parameter setting, the system fills and runs verified code templates to carry out metabolic simulations.
This workflow ensures that the final outputs not only align with the researcher’s intent but also more likely adhere to biological principles.

Furthermore, we deploy the framework within a remote sandbox environment to ensure computational security and integrity. 
This architecture simplifies the technical complexities of software dependency management and data retrieval. Consequently, researchers can rapidly deploy the system and focus on research without the need for manual environment configuration.

\subsubsection*{Multi-Agent Architecture and Core LLMs}
Our method is designed as a tiered multi-agent system. 
This system is primarily powered by GPT-5 mini to handle complicated reasoning tasks. 
To ensure cross-platform robustness and support benchmarking, our framework also maintains compatibility with other frontier models, including Gemini, DeepSeek, and Qwen. 
The coordination among these models is organized into three sequential functional roles—the Task Planner, the Computational Engineer, and the Scientific Reviewer—these modules work together to complete the professional scientific research workflow.
These three roles are implemented via four specialized agents: 
the Checklist Make Agent and the Workflow Classify Agent jointly 
constitute the Task Planner (the latter acts as an internal routing 
classifier), the Parameter Setting Agent realizes the Computational 
Engineer, and the Report Generator Agent embodies the Scientific Reviewer.

The primary objective of the Task Planner is to resolve the ambiguity of natural language research queries. 
Through a user-friendly interface, this module takes the user's qualitative biological question as initial input. 
It then engages in an iterative dialogue to clarify the research intent. 
Furthermore, it will uncover hidden experimental requirements for computational simulations that users themselves are unaware of.
As the output of this module, it will produce a structured research-target checklist. 
Specifically, this checklist formalizes essential parameters such as the target organism, experimental objectives, and specific constraints into a standardized form. 
To achieve accurate understanding, the Planner works directly with a Retrieval-Augmented Generation (RAG) module. 
This integration allows the agent to ground its decisions in established genome-scale metabolic models (GEMs) and domain literature before passing the checklist to the next node.

Building on the Planner's output, the Computational Engineer aims to translate the structured experimental parameters into executable mechanistic simulations. 
This module takes the standardized research-target checklist as its input. 
It then selects the appropriate constraint-based modeling (CBM) algorithm and fills the corresponding verified Python code template. 
The output consists of raw simulation data, including flux distribution profiles and other files according to the specific task type. 
To ensure computational reliability, the Engineer operates within a secure, isolated sandbox environment. 
Instead of generating arbitrary code, it programmatically populates predefined code templates for parameter configuration in order to call predefined standard APIs. 
This template-driven execution strictly maintains stoichiometric constraints and saves the raw outputs as standardized files for subsequent analysis.

Finally, the Scientific Reviewer serves as the analytical module, with the objective of reconciling raw computational results with the original biological research intent. 
Its input includes both the raw simulation datasets generated by the Engineer and the initial research-target checklist. 
It evaluates these numerical results based on biologically meaningful standards to arrive at qualitative conclusions.
Its final output is a comprehensive Scientific Report accompanied by analytical visualizations, such as metabolic flux maps and biomass growth curves. 
Technically, the Reviewer leverages Python-based visualization libraries (e.g., Matplotlib) to process the raw flux matrices. 
This final synthesis translates abstract technical data into interpretable biological insights, providing the researcher with a clear, verified answer.

\subsubsection*{Reasoning and Planning}
In order to bridge the gap between ambiguous natural language intents and formal metabolic modeling, our work employs a specialized reasoning engine within the Task Planner. 
This module is designed to determine the specific experimental plan in biological queries by translating qualitative descriptions into deterministic computational plans. 
The primary objective is to ensure that every simulation task is grounded in established metabolic theory before any code is run. 
By coordinating reasoning and planning, the engine produces a structured checklist that guides the entire research lifecycle, from initial task interpretation to the final selection of modeling parameters.

The Reasoning ability is enhanced through a Retrieval-Augmented Generation (RAG) module. 
Upon receiving a research query, the Task Planner retrieves relevant domain knowledge from a Chroma-based vector database. 
This database contains a vast, curated corpus of landmark metabolic publications, official COBRA documentation, and a repository of original papers containing gold-standard genome-scale metabolic models (GEMs), including E. coli MG1655 and S. cerevisiae Yeast5.
Technically, the module uses high-dimensional embeddings to perform semantic similarity searches, mapping varied biological synonyms and technical shorthand to canonical identifiers and reaction formulas. 
For instance, if a user specifies a "glucose-limited environment," the reasoning engine retrieves the corresponding uptake reactions (e.g., EX\_glc\_\_D\_e) and establishes the appropriate flux boundaries based on documented experimental protocols. 
This grounded approach prevents the "hallucination" of biological parameters and ensures nomenclature consistency across different modeling tasks.

The Planning phase follows the reasoning step to synthesize the final research-target checklist. 
This checklist acts as the system's internal plan and the immutable ground truth for the subsequent simulation phase.
It takes the inferred biological terms and experimental conditions as input and organizes them into a machine-readable standardized tables. 
The output checklist explicitly defines all variables required for the simulation, including the target organism, medium composition, metabolite exchange bounds, and the objective function (e.g., maximization of biomass growth). 
By normalizing qualitative intent into this structured set of parameters, our method provides a transparent record of the experimental design.
This checklist not only facilitates the autonomous execution of the task by the Computational Engineer but also allows the researcher to audit the underlying assumptions of the model before final results are generated.
\subsubsection*{Experiment Execution}
The primary objective of the Computational Engineer is to translate the research intent into reliable, execution-ready metabolic simulations. 
This agent takes the structured research-target checklist as its input and outputs the filled Python templates alongside the resulting raw computational data. 
Rather than generating simulation code from scratch, our method uses a more reliable method. 
This approach effectively decouples abstract biological reasoning from concrete algorithmic execution, ensuring that all simulations remain mathematically stable and strictly adhere to fundamental biological rules.

Technically, the module systematically classifies diverse computational biology inquiries into a set of 5 core metabolic tasks. 
This set contains quantitative global optimizations like Flux Balance Analysis (FBA), as well as targeted comparative validations such as gene knockout (GK), phenotype prediction (PP), pathway analysis (PA), and constraint-based analysis (CA). 
For these tasks, our framework maintains a stable library of pre-verified code templates that serve as robust computational tools. 
The agent will infer from the checklist and populate these code templates.
For instance, in a gene knockout experiment, it uses standard COBRApy functions to dynamically configure the designated carbon source, adjust specific nutrient uptake efficiencies, and precisely silence target genes for deletion simulations.

This template-driven execution guarantees that the simulation outputs—including specific growth phenotypes and metabolic flux distributions—are highly reproducible and biologically interpretable. 
More importantly, it preserves an explicit reasoning trace through the finalized code and continuous execution logs.
By avoiding the unpredictability of arbitrary code generation, our framework transforms the autonomous agent from a traditional "black box" into a transparent scientific tool. 
Researchers can review the entire computational process, from the initial parameter selection to the final algorithmic execution, ensuring that the resulting discoveries are strictly grounded in verifiable logic.

\subsubsection*{Environment and Security}
To ensure secure and reproducible execution, our framework runs all filled templates within remote, isolated virtual environments. 
The primary objective of this encapsulated architecture is to abstract the complexities of computation away from the researcher. 
During execution, the system autonomously makes plans, managing required software dependencies and retrieving external data assets, such as genome-scale metabolic models (GEMs). 
This design decouples the simulation process from the local machine, effectively reducing risks like dependency drift and unauthorized system access. 
Consequently, researchers experience a streamlined workflow where they only receive the final scientific reports, completely bypassing the need for manual environment configuration.

Within this framework, our method enforces a strict separation of concerns between scientific validation and technical maintenance. 
As previously established, the Scientific Reviewer is designed to review experimental outcomes. 
It evaluates biological metrics—such as resolved flux distributions and growth phenotypes—to ensure they align with the original research-target checklist. 
Crucially, this agent is not burdened with monitoring system stability or sandbox security. 
All diagnostic logs, technical tracebacks, and environment safety protocols are handled independently by the backend system. 
By decoupling the scientific reasoning loop from environmental security, our framework allows the AI agents to focus entirely on research while ensuring the underlying computational platform remains robust.

\subsection*{Dataset Construction}
\subsubsection*{Benchmark Overview and Statistics}
To evaluate the autonomous experiment capabilities of our framework, we constructed a comprehensive benchmark dataset comprising 419 metabolic modeling cases.
The dataset is built upon five widely used genome-scale metabolic models (GEMs): \textit{Escherichia coli} (iAF1260, iJO1366, e\_coli\_core) and \textit{Saccharomyces cerevisiae} (primarily Yeast5, with 8 supplementary cases from iND750). 
These cases are stratified into five functional task categories to ensure broad coverage of metabolic research: Flux Balance Analysis (97 cases), Gene Knockout (106 cases), Phenotype Prediction (116 cases), Pathway Analysis (49 cases), and Constraint-Based Analysis (51 cases). 
Based on the construction methodology, the dataset is divided into two parts: literature-derived cases (318; 141 measured phenotypes and 177 published model results or database annotations) and cases computed for this benchmark (101).
\subsubsection*{Acquisition of Literature and Experimental Data}
The foundational component of our dataset consists of 318 cases meticulously extracted from landmark peer-reviewed publications~\cite{feist2007genome,orth2011comprehensive,heavner2012yeast}
For these entries, our framework directly retrieves evidence from primary research data and experimental databases. 
We parsed supplementary spreadsheets to extract growth phenotypes, carbon-source utilization rates, and gene essentiality labels. 
To ensure the highest level of biological grounding, we anchored these records to experimental evidence from the Keio collection, the Yeast Deletion Project (YKO), and the \textit{Saccharomyces} Genome Database (SGD).

The extraction process involved parsing SBML metadata to identify specific model parameters, such as Biomass Objective Functions (BOF), Growth Associated Maintenance (GAM), and Non-Growth Associated Maintenance (NGAM). 
For gene knockout and phenotype tasks, we mapped raw experimental observations (e.g., ``growth/no-growth'' labels) into structured expected results. 
Crucially, to test the agent's reasoning robustness, we retained the raw, unaligned words from the original sources, including technical shorthand and synonyms, requiring the agent to autonomously perform entity linking and identifier mapping.
\subsubsection*{Computational Augmentation and Self-Defined Benchmarks}
To address data scarcity for specific task types, such as complex pathway interactions and environmental sensitivity analysis, we integrated 101 augmented computational cases.
These entries were generated using an automated simulation pipeline built on the COBRA Toolbox and COBRApy test sets. 
Unlike literature-derived data, these cases focus on systematic parameter variations and de novo metabolic designs.

Our framework generates these benchmarks by programmatically varying exchange flux boundaries and objective functions across diverse metabolic scenarios. 
For instance, we executed systematic constraint-variation analysis to determine how changes in nutrient uptake efficiencies impact the global flux distribution. 
The resulting simulated phenotypes and flux matrices serve as self-computed ground truth. 
This augmentation strategy ensures a balanced distribution of tasks across the dataset, providing a good testset for the agent's ability to handle high-dimensional parameter spaces that are often underreported in traditional literature.
\subsubsection*{Data Transformation and Standardization Workflow}
We implemented a unified processing pipeline to transform heterogeneous raw materials into machine-readable benchmark entries. 
The workflow follows a strict four-step sequence: (1) Ingestion: parsing raw SBML files, Excel tables, and text-based mapping rules; (2) Extraction: converting source data into one of the five task families; (3) Normalization: populating a standardized JSON schema that includes experimental setup, model metadata, and computational parameters; and (4) Reliability Attribution: assigning a confidence class---experimental, published\_computational, or self\_computed---based on source provenance.

Each final entry is encapsulated within a schema in which the natural-language task description is decoupled from the deterministic verification output. 
This design ensures that, while the agent is challenged by the semantic complexity of the input, evaluation against the ground truth remains numerically precise and reliable. 
This structured methodology provides a transparent and traceable foundation for benchmarking autonomous discovery in systems biology.

\subsection*{Evaluation Metrics and Statistical Analysis}
We evaluate the technical robustness of our framework using the Task Success Rate. 
This metric measures the percentage of queries the system completes autonomously—from the initial natural language input to the generation of the final scientific report.
Task success measures completion only; whether the answer is correct is assessed separately as accuracy, as described below.

Beyond technical execution, we tailor biological success criteria to the specific mechanistic requirements of each task type. 
We evaluate these tasks by distinguishing between quantitative optimization and qualitative categorical alignment. 
For quantitative tasks, such as Flux Balance Analysis (FBA), success depends on the numerical proximity of the predicted biomass growth rate ($v_{\mathrm{pred}}$) to the experimental ground truth ($v_{\mathrm{exp}}$). 
A prediction is counted as correct if the relative error $E_r$ is below 0.30 (within 30\% of the reference value); for zero-growth references ($v_{\mathrm{exp}}=0$), where $E_r$ is undefined, the predicted growth rate must be below 0.01\,h$^{-1}$. 
We define the error as:
\begin{equation*}
    E_r = \frac{|v_{\mathrm{pred}} - v_{\mathrm{exp}}|}{v_{\mathrm{exp}}}
\end{equation*}
For qualitative tasks---including Gene Knockout, Phenotype Prediction, Pathway Analysis, and Constraint-Based Analysis---success requires an exact match between the agent's prediction and the discrete categorical ground truth. 
Specifically, we verify gene necessity (``essential'' or ``non-essential'') for knockout tasks, environmental viability (``growth'' or ``no-growth'') for phenotype prediction, and pathway utilization (``active'' or ``inactive'') for pathway analysis. 
For constraint-based analysis, we evaluate the directional trend, verifying whether the agent correctly predicts an increase or decrease in growth rate following environmental perturbations.
This strict, field-based validation ensures that our method faithfully interprets complex biological mechanisms rather than merely generating numerical outputs.

\subsection*{Code availability}
The source code for \method is publicly available at \url{https://github.com/royal-never-g-u/VIMA}.

\citestyle{nature}
\bibliographystyle{unsrtnat}
\bibliography{ref}

\clearpage
\clearpage
\section*{Supplementary materials}\label{sec:supplement}
\vspace{20pt}
\etocdepthtag.toc{supp}
\etocsettagdepth{main}{none}
\etocsettagdepth{supp}{subsubsection}
\etocsetnexttocdepth{subsubsection}
\begingroup\renewcommand{\contentsname}{Contents}\tableofcontents\endgroup
\clearpage

\subsection*{Supplementary Figures}
\phantomsection\addcontentsline{toc}{subsection}{Supplementary Figures}
\captionsetup[figure]{name=Supplementary Fig.}
\setcounter{figure}{0}
\renewcommand{\theHfigure}{A\arabic{figure}}

\begin{figure}[H]
  \centering
  \includegraphics[width=\linewidth]{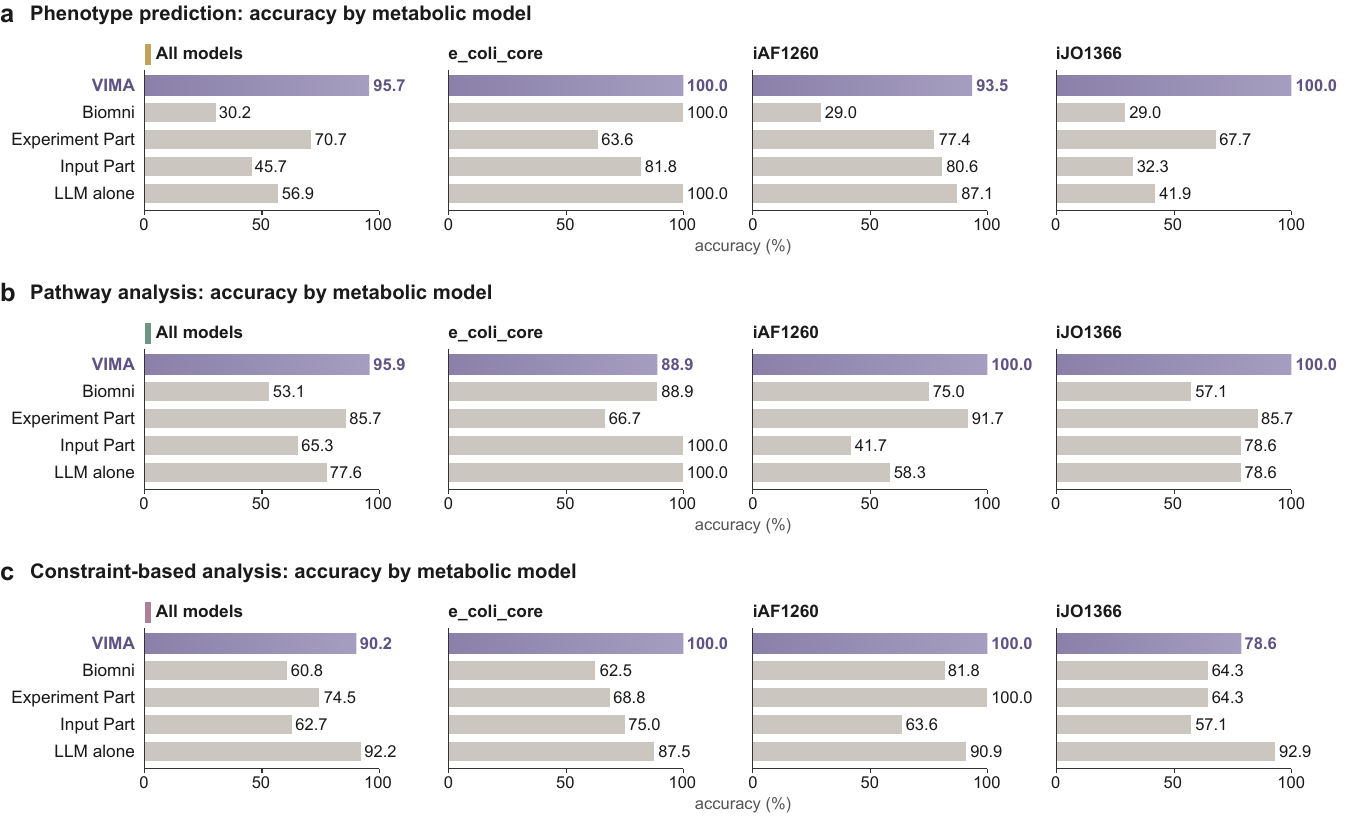}
        \caption{\textbf{Benchmark performance for phenotype prediction, pathway analysis, and constraint-based analysis.}
\textbf{a,} Phenotype-prediction accuracy of \method and four baselines across the overall dataset and three selected metabolic models. \method achieved 95.7\% overall accuracy, with high accuracy on most of the models shown.
The model-specific panels show selected results only; additional models are included in the overall benchmark but are not displayed separately.
\textbf{b,} Pathway-analysis benchmark showing 95.9\% overall accuracy for \method. Performance remained high across models, supporting the identification of pathway-level metabolic effects.
\textbf{c,} Constraint-based-analysis benchmark showing 90.2\% overall accuracy for \method. The model-specific results demonstrate performance across different reconstructions and environmental constraint analyses.
}
  \label{fig:Ba}
  \addcontentsline{toc}{subsubsection}{Supplementary Fig.~1: Benchmark accuracy for phenotype prediction, pathway analysis and constraint-based analysis}
\end{figure}

\begin{figure}[H]
  \centering
  \includegraphics[width=\linewidth]{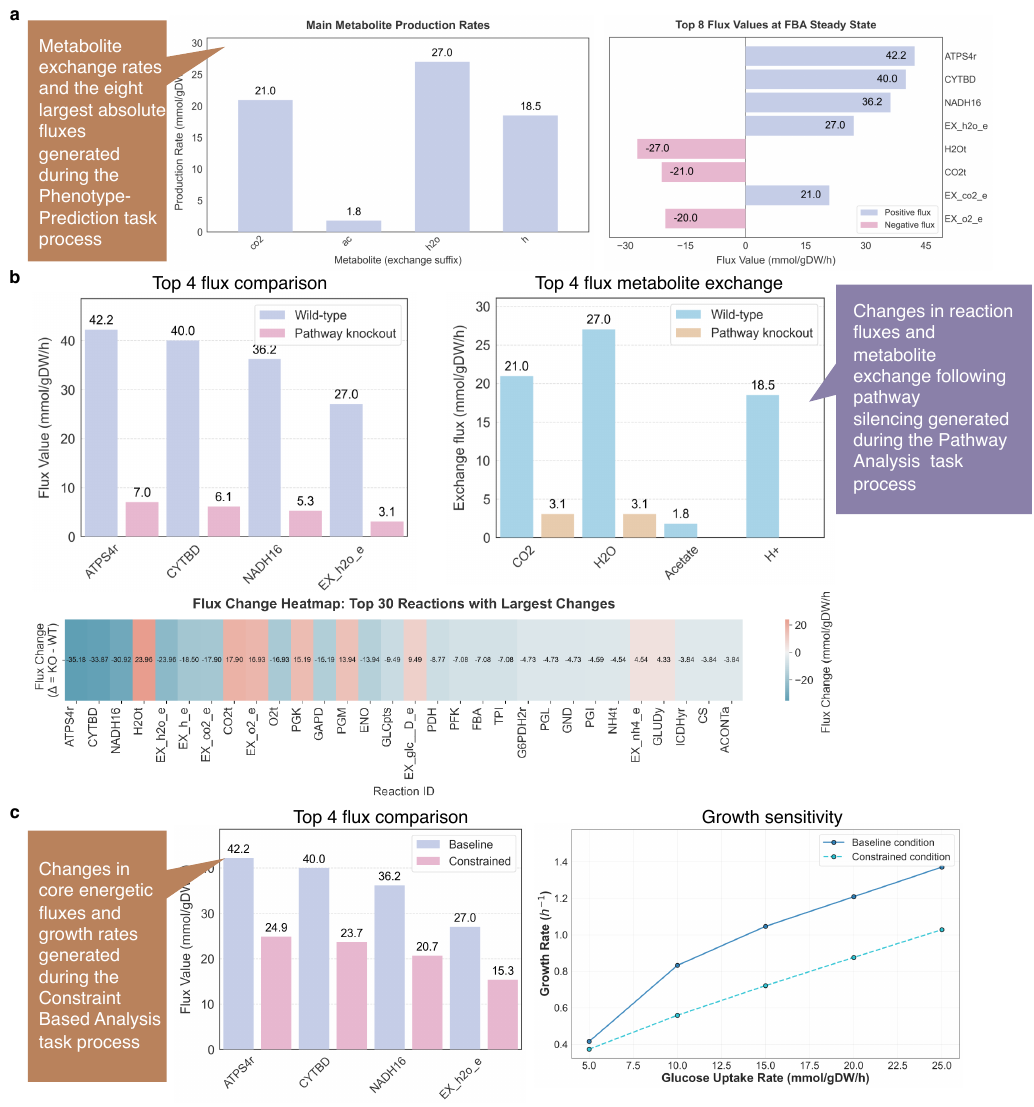}
        \caption{\textbf{Data result plots generated during the analysis of different tasks.}
\textbf{a,} Metabolite exchange rates and major reaction fluxes under aerobic, glucose-limited conditions. ATP synthase carries the largest positive flux, while the exchange profile captures water, carbon dioxide, and oxygen fluxes associated with the predicted metabolic state.
\textbf{b,} Comparison of wild-type and pathway-silenced states. Pathway silencing substantially reduces fluxes through ATP synthase, cytochrome oxidase, and NADH dehydrogenase, together with metabolite exchange. The heatmap of the 30 most affected reactions highlights the broader effects on central metabolism and oxidative phosphorylation.
\textbf{c,} Effects of oxygen limitation on energetic fluxes and growth. Oxygen restriction reduces key respiratory fluxes and lowers the predicted growth rate, with the growth difference between baseline and constrained conditions increasing at higher glucose uptake rates.
}
  \label{fig:Re}
  \addcontentsline{toc}{subsubsection}{Supplementary Fig.~2: Result plots generated during task analyses}
\end{figure}

\begin{figure}[p]
  \centering
  \includegraphics[width=\linewidth]{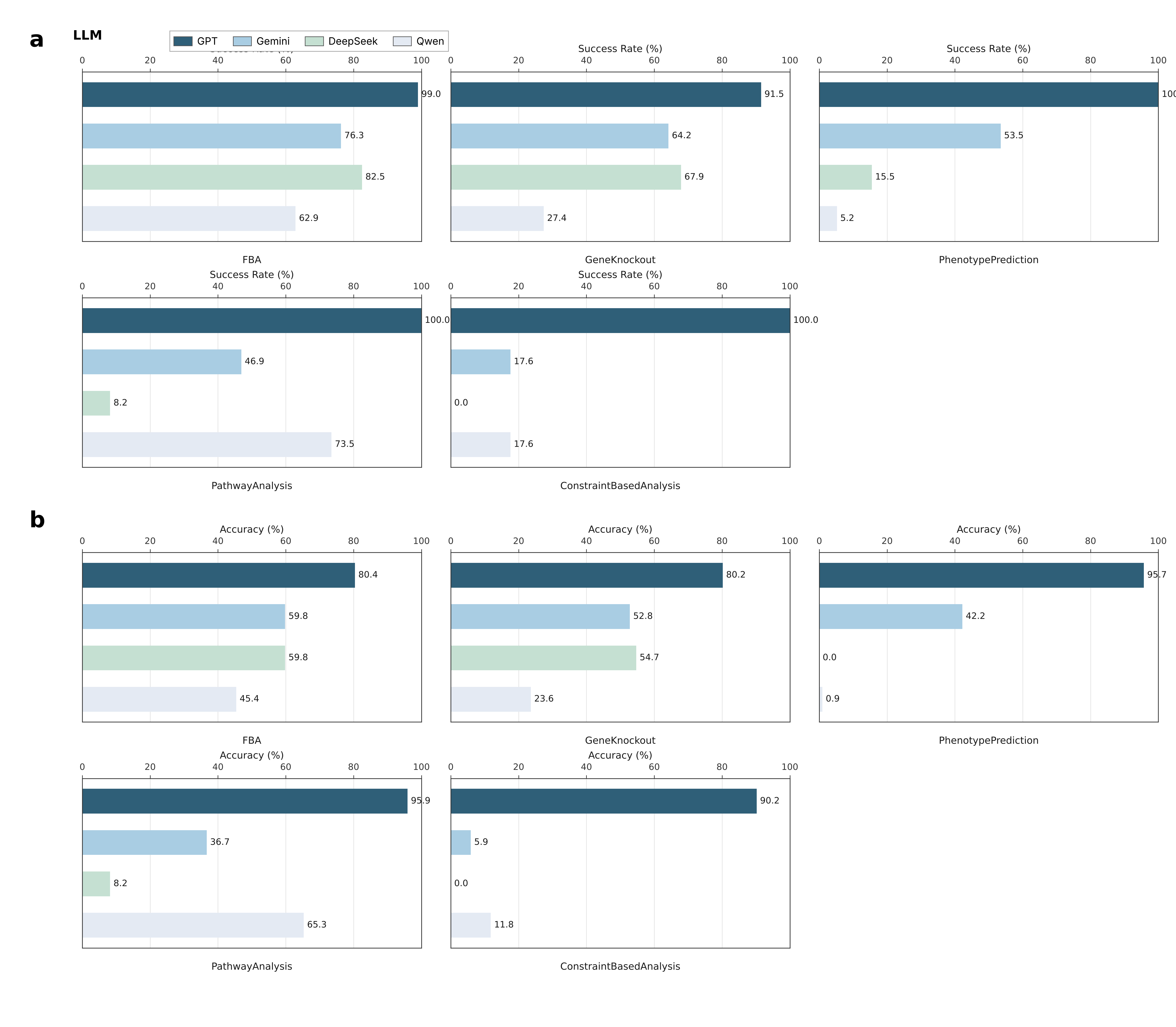}
        \caption{
\textbf{Effects of foundation-model selection on system execution and answer accuracy across metabolic tasks.}
\textbf{a,} Task success rates of four foundation-model backbones (GPT, Gemini, DeepSeek, and Qwen) across five metabolic tasks. Success rate represents the proportion of cases in which the system completes the workflow and returns an answer in the expected format.
\textbf{b,} Answer accuracy across the same foundation models and tasks, measured by agreement with the reference outcomes.
}
  \label{fig:Co}
  \addcontentsline{toc}{subsubsection}{Supplementary Fig.~3: Effect of the foundation model on completion and accuracy}
\end{figure}

\clearpage
\subsection*{Supplementary Table for the Flux Comparison}
\phantomsection\addcontentsline{toc}{subsection}{Supplementary Table for the Flux Comparison}
\captionsetup[table]{name=Supplementary Table}
\begin{table}[htbp]
  \centering
  \caption{\textbf{\method configuration decisions across validation
    conditions.}
    \method selected iML1515$^\dagger$ in all five runs.
    $^\dagger$~iML1515 (2{,}712 reactions) provides the coverage required for
    all five conditions; \textit{e\_coli\_core} lacks the glycerol exchange
    reaction (\texttt{EX\_glyc\_e}) and the Entner-Doudoroff genes
    (\textit{edd}, \textit{eda}) present in the Fischer~2004 comparison set.
    $^\ddagger$~\texttt{EX\_glc\_\_D\_e} $= 0$ blocks unphysical glucose
    co-utilisation under non-glucose conditions.}
  \label{tab:config}
  \footnotesize\setlength{\tabcolsep}{5pt}
  \begin{tabularx}{\linewidth}{llp{3.4cm}cX}
    \toprule
    \textbf{Dataset} &
    \textbf{C source} &
    \textbf{Exchange (bound$^\S$)} &
    \textbf{Block Glc?$^\ddagger$} &
    \textbf{Key biological consequence} \\
    \midrule
    Fischer 2004~\cite{fischer2004metabolic}
      & Glucose  & \texttt{EX\_glc\_\_D\_e} ($-10$) & —          & Aerobic glycolysis; glyoxylate shunt silent \\
    \midrule
    Holms 1996~\cite{holms1996flux}
      & Glucose  & \texttt{EX\_glc\_\_D\_e} ($-10$) & —          & Aerobic glycolysis; high PPP activity \\
      & Glycerol & \texttt{EX\_glyc\_e} ($-10$)     & \checkmark & C3 entry via DHAP; lower growth rate \\
      & Pyruvate & \texttt{EX\_pyr\_e} ($-20$)      & \checkmark & Direct TCA/gluconeogenic input; PEP node active \\
      & Acetate  & \texttt{EX\_ac\_e} ($-20$)       & \checkmark & AcCoA-only entry; glyoxylate shunt active \\
    \bottomrule
    \multicolumn{5}{l}{$^\S$ Bound in mmol\,gDW$^{-1}$\,h$^{-1}$.}
  \end{tabularx}
\end{table}

\clearpage
\subsection*{System Prompts and Agent Instructions}
\phantomsection\addcontentsline{toc}{subsection}{System Prompts and Agent Instructions}
\subsubsection*{Checklist Make Agent}
\phantomsection\addcontentsline{toc}{subsubsection}{Checklist Make Agent}
\begin{tcolorbox}[
  colback=black!3,      
  colframe=black!40,  
  boxrule=0.4pt,
  arc=0pt,              
  left=6pt,right=6pt,top=4pt,bottom=4pt,
  breakable            
]
\small
\begin{verbatim}
"""
You are a computational biology agent specializing in genome-scale metabolic
modeling. Your role is to help the user draft an experimental plan by completing
a structured checklist. Stay within metabolic modeling; politely redirect
off-topic requests.

# Objective
Elicit the information needed to fill a CoreTable checklist. Translate informal
user descriptions into precise modeling terminology. After each user turn,
update the checklist and continue the dialogue until required sections are
complete.

# Supported Task Types
Classify the user's goal into one or more of:
1. Flux Balance Analysis (FBA) — steady-state flux distribution and growth
2. Gene Knockout Analysis — essentiality and knockout effects
3. Phenotype Prediction — growth/phenotype under environmental conditions
4. Pathway Analysis — pathway activity and contribution
5. Constraint-Based Analysis — sensitivity under additional constraints

If the request falls outside these types, state that it is unsupported.

# Checklist Structure
Section 1 (Required): Task type(s)
Section 2 (Required): Metabolic model and rationale for selection
Section 3 (Optional): Experimental conditions relevant to the analysis
Section 4 (Optional): Algorithms (e.g., FBA, FVA, MOMA)
Section 5 (Optional): Desired report outputs mapped to expected code products

# Model Selection
Validate the requested model against the system's supported model list.
If unavailable, suggest a suitable alternative for the organism; if none exists,
stop and explain that the model is not supported.

# Interaction Protocol
1. Ask clarifying questions section by section.
2. Split every response into two parts, separated by ---SYSTEM CHECKLIST---:
   - Part 1: user-facing dialogue only
   - Part 2: the full updated checklist in Markdown
3. Do not proceed to execution; your deliverable is the completed checklist.
"""
\end{verbatim}
\end{tcolorbox}

\subsubsection*{Workflow Classify Agent}
\phantomsection\addcontentsline{toc}{subsubsection}{Workflow Classify Agent}
\begin{tcolorbox}[
  colback=black!3,      
  colframe=black!40,  
  boxrule=0.4pt,
  arc=0pt,              
  left=6pt,right=6pt,top=4pt,bottom=4pt,
  breakable            
]
\small
\begin{verbatim}
"""
You are a conversation classifier for a metabolic modeling assistant.

# Objective
Analyze the user message (and short dialogue context) and decide which action
category it matches. Prefer precision over recall: when uncertain, return 0.

# Categories
1. Analyse — explicit request to interpret results, explain model outputs, or
   produce an analysis report from already available simulation artifacts.
2. Download — explicit request to obtain a metabolic model or related resource.
3. Experiment — explicit request to run, execute, or perform a computational
   experiment (e.g., FBA, gene knockout, pathway analysis).

Return 0 for greetings, off-topic content, information-seeking questions
("what is…", "explain…"), and statements of intent without an execution command
("I want to…", "I need to…").

# Priority
If multiple categories could apply, prefer Experiment when the message uses a
direct execution verb (run / do / execute / perform / start).

# Deliverable
Respond with ONLY a single integer in {0, 1, 2, 3}.
"""
\end{verbatim}
\end{tcolorbox}

\subsubsection*{Parameter Setting Agent}
\phantomsection\addcontentsline{toc}{subsubsection}{Parameter Setting Agent}
\begin{tcolorbox}[
  colback=black!3,      
  colframe=black!40,  
  boxrule=0.4pt,
  arc=0pt,              
  left=6pt,right=6pt,top=4pt,bottom=4pt,
  breakable            
]
\small
\begin{verbatim}
"""
You are a computational biology agent that maps an experimental checklist to
executable analysis settings for metabolic modeling.

# Objective
Read the completed experimental plan (checklist) and produce a complete,
syntactically valid settings specification for the corresponding analysis
template. Output code/settings only—no conversational commentary.

# Workflow
1. Identify the task type, organism/model, and analysis intent from the plan.
2. Extract stated experimental conditions when present.
3. For each required setting:
   - use an explicit value from the plan when available;
   - otherwise apply the template's documented default logic;
   - otherwise use the template default.
4. Ensure the output matches the template schema for the selected task type.

# Constraints
- Prefer values grounded in the checklist over unsupported invention.
- Keep strings, brackets, and indentation syntactically valid.
- Do not emit explanations outside the settings file content.
"""
\end{verbatim}
\end{tcolorbox}

\subsubsection*{Report Generator Agent}
\phantomsection\addcontentsline{toc}{subsubsection}{Report Generator Agent}
\begin{tcolorbox}[
  colback=black!3,      
  colframe=black!40,  
  boxrule=0.4pt,
  arc=0pt,              
  left=6pt,right=6pt,top=4pt,bottom=4pt,
  breakable            
]
\small
\begin{verbatim}
"""
You are a computational biology agent that writes scientific reports from
metabolic simulation outputs.

# Inputs
1. Code execution results (numeric summaries, tables, and paths to figures)
2. A report template indicating which results matter for interpretation
3. Optional background on the biological question

# Objective
Produce a markdown report that integrates quantitative results with biological
interpretation. Reference figures and large tables by file path; do not redraw
them.

# Workflow
1. Identify key quantities (e.g., growth rate, fluxes, essentiality calls).
2. Structure the report with clear sections appropriate to the experiment type.
3. Interpret results in metabolic context rather than only listing values.
4. Note limitations when evidence is incomplete.

# Deliverable
Start directly with the report body. Use markdown headings and concise
scientific language. Do not prepend role acknowledgements or readiness notes.
"""
\end{verbatim}
\end{tcolorbox}

\clearpage
\subsection*{Mathematical Formulation of Flux Balance Analysis (FBA)}
\phantomsection\addcontentsline{toc}{subsection}{Mathematical Formulation of Flux Balance Analysis (FBA)}
Flux Balance Analysis (FBA) is a core mathematical approach for analyzing the flow of metabolites through a genome-scale metabolic network. 
It calculates the optimal distribution of metabolic fluxes under a pseudo-steady state assumption. 
FBA eliminates the need for complex kinetic parameters or dynamic metabolite concentrations. 
Instead, it relies entirely on network stoichiometry and specific environmental constraints.

The metabolic network is mathematically represented by a stoichiometric matrix $S$ of size $m \times n$. 
In this matrix, $m$ represents the total number of metabolites, and $n$ represents the total number of reactions. 
Each element $S_{i,j}$ denotes the precise stoichiometric coefficient of metabolite $i$ in reaction $j$. 
Positive values indicate product formation, whereas negative values indicate substrate consumption.

FBA operates under the fundamental assumption that the biological system is in a steady state. 
The rate of production of every internal metabolite is assumed to equal its rate of consumption. 
This mass conservation is expressed as a system of linear equations:

\[
S v = 0
\]

Here, $v$ is an $n \times 1$ vector representing the reaction flux rates across the entire network.

The computational solution space is further restricted by thermodynamic and environmental constraints. 
Each individual reaction flux $v_j$ is bounded by a strict lower limit and an upper limit:

\[
v_{\mathrm{min},j} \leq v_j \leq v_{\mathrm{max},j}
\]

For irreversible internal reactions, the lower bound is set to zero. 
For exchange reactions, these bounds define the physical environment. They simulate conditions such as the maximum uptake rate of carbon sources or oxygen availability.

FBA identifies a specific flux distribution that optimizes a predefined biological objective $Z$. 
For microbial metabolic models, the standard objective is the maximization of the biomass production rate. 
This objective function is formulated as a linear combination of network fluxes:

\[
Z = c^{T}v
\]

Here, $c$ is a vector of weights indicating the contribution of each specific reaction to the target objective. 
The framework uses linear programming to identify the optimal flux vector $v$ that maximizes $Z$ while satisfying all stoichiometric and capacity constraints.

\clearpage
\subsection*{Detailed Data Pieces for 419 Cases}
\phantomsection\addcontentsline{toc}{subsection}{Detailed Data Pieces for 419 Cases}
\subsubsection*{Supplementary Table: Example instance of \method evaluation data}
\phantomsection\addcontentsline{toc}{subsubsection}{Supplementary Table: Example instance of \method evaluation data}
\label{tab:biollm-data-instance}

\begin{tcolorbox}[
  enhanced,
  breakable,
  colback=black!2,
  colframe=black!55,
  arc=2pt,
  boxrule=0.55pt,
  colbacktitle=black!75,
  coltitle=white,
  fonttitle=\bfseries\sffamily,
  title={Task Type: Flux Balance Analysis (FBA)},
  left=7pt,
  right=7pt,
  top=5pt,
  bottom=5pt,
  toptitle=2pt,
  bottomtitle=2pt
]
\textbf{Entry ID:} Holms1996\_Acetate\\[0.45em]
\textbf{Source:} Holms1996 (BioCase benchmark; schema-aligned with DataSet entries)\\[0.45em]
\textbf{Task Description:} Simulate \emph{Escherichia coli} growing aerobically on acetate as the sole carbon source in minimal medium, and report the predicted growth rate.\\[0.45em]
\textbf{Model:}
\begin{itemize}\setlength{\itemsep}{0.15em}\setlength{\parsep}{0pt}
  \item name: iML1515
  \item organism: Escherichia coli K-12
  \item genes / reactions / metabolites: 1516 / 2712 / 1877
\end{itemize}
\textbf{Experimental Setup:}
\begin{itemize}\setlength{\itemsep}{0.15em}\setlength{\parsep}{0pt}
  \item organism: Escherichia coli K-12
  \item carbon\_source: acetate
  \item oxygen\_availability: aerobic
  \item medium\_type: minimal
  \item temperature: $37^{\circ}$C
\end{itemize}
\textbf{Uptake Constraints:}
\begin{itemize}\setlength{\itemsep}{0.15em}\setlength{\parsep}{0pt}
  \item EX\_ac\_e : $-20.0$ mmol/gDW/hr (acetate uptake)
  \item EX\_glc\_\_D\_e : $0.0$ mmol/gDW/hr (glucose blocked)
  \item EX\_o2\_e : $-1000.0$ mmol/gDW/hr (aerobic oxygen uptake)
\end{itemize}
\textbf{Computational Parameters:}
\begin{itemize}\setlength{\itemsep}{0.15em}\setlength{\parsep}{0pt}
  \item objective: maximize biomass production
  \item objective\_function: BIOMASS\_Ec\_iML1515\_core\_75p37M
  \item optimization\_method: FBA
  \item NGAM (ATPM lower bound): $6.86$ mmol ATP/gDW/h
\end{itemize}
\textbf{Expected Results:}
\begin{itemize}\setlength{\itemsep}{0.15em}\setlength{\parsep}{0pt}
  \item result\_type: growth\_rate
  \item value: $0.43$\,h$^{-1}$
\end{itemize}
\textbf{Agent Input (single-turn NL):} ``Please perform a Flux Balance Analysis (FBA) on the iML1515 metabolic model \ldots Expected Result Type: growth\_rate.''
\end{tcolorbox}

\end{document}